\documentclass[%
 aip,
 amsmath,amssymb,
reprint,%
]{revtex4-1}

\usepackage{graphicx}
\usepackage{dcolumn}
\usepackage{bm}

\usepackage[utf8]{inputenc}
\usepackage[T1]{fontenc}
\usepackage{mathptmx}
\usepackage{etoolbox}
\usepackage{booktabs}

\makeatletter
\def\@email#1#2{%
 \endgroup
 \patchcmd{\titleblock@produce}
  {\frontmatter@RRAPformat}
  {\frontmatter@RRAPformat{\produce@RRAP{*#1\href{mailto:#2}{#2}}}\frontmatter@RRAPformat}
  {}{}
}%
\makeatother

\usepackage{pgffor}

\begin{document}

\title[]{Rotational-Doppler Fourier-transform absorption spectroscopy: experimental proof of principle}

\author{S. Larnimaa}
 \affiliation{Department of Chemistry, University of Helsinki, FI-00560, Helsinki, Finland}
  \email{santeri.larnimaa@helsinki.fi}
\author{M. Vainio}%
 \affiliation{Department of Chemistry, University of Helsinki, FI-00560, Helsinki, Finland}

\date{\today}

\begin{abstract}
In [AIP Adv. 14, 105329 (2024)] we proposed a new Fourier-transform  spectroscopy (FTS) technique that would employ a special optical vortex frequency-comb light source (where each optical frequency component would be characterized by a distinct vortex order) and an interferometer utilizing the rotational Doppler effect. Owing to the scarce availability of the optical vortex frequency combs, we had performed preliminary testing on the feasibility of the technique using a tuneable continuous-wave laser with a single optical frequency and vortex order at a time. What the demonstration lacked was proof that the proposed technique would indeed work when multiple optical frequencies and vortex orders are simultaneously present in the measurement. In this article, we prove exactly that. Using an acousto-optic modulator as an optical-frequency shifter, a vortex plate and a collection of beam samplers and combiners, we multiplex three optical beams each with a distinct optical frequency and vortex order. Even though the resulting optical vortex frequency comb spans only three modes, this simple system allows us to study in detail several new features that the beam multiplexing may have on the measurements, assisting future efforts toward scale-up.
\end{abstract}


\maketitle 

\section{Introduction}
Optical vortex beams are typically characterized as having a helical phase front and a donut-shaped intensity distribution \cite{shen_optical_2019,stoyanov_optical_2023}. For example, any well-behaved transverse electric-field distribution can be expressed as a linear combination of the Laguerre--Gaussian modes \cite{vallone_role_2017}, where the mode with the topological charge $l=0$  without radial nodes is the ever-familiar Gaussian laser beam. Vortex beams with the azimuthal winding of the phase $\exp(\mathrm{i}l\theta)$ with $l\neq 0$ have found various applications, including optical manipulation of microscopic particles, optical communications, imaging and microscopy, and quantum information \cite{shen_optical_2019}.

Among the various approaches for vortex beam generation \cite{wang_generation_2021,fatkhiev_recent_2021,wang_recent_2018}, a fairly recent and intriguing new device is an optical vortex frequency comb generator, where each optical frequency comb mode is characterized by a distinct topological charge. The current demonstrations of such devices are based on microcombs with angular gratings, achieving optical bandwidths of a few hundred nanometers, a few tens of vortex modes, and free-spectral ranges in the few-hundred-GHz regime \cite{chen_integrated_2024,liu_integrated_2024,li_coherent_2024}. In Ref. \citenum{larnimaa_fourier-transform_2024} we proposed that such light sources could potentially be combined with an interferometric device utilizing the rotational Doppler effect to perform Fourier-transform absorption spectroscopy. 

The rotational Doppler effect (RDE) is a phenomenon that modifies the optical frequency of light when the beam interacts with a rotating object \cite{emile_rotational_2023,qiu_rotational_2022}. The object can be viewed as a transfer function that modifies the topological charge contents of the incoming optical field, for example, by inducing spatial reflectivity or phase changes. The rotation can be viewed as time-dependent evolution of the azimuthal origin of the transfer function, which can be shown to result in an optical frequency shift of the reflected light by $[l+m] f_\mathrm{rot}$, where $l$ and $m$ are the topological charges of the incident and reflected fields, respectively, and where $f_\mathrm{rot}$ is the rotational frequency of the object \cite{zhou_theoretical_2016,fang_sharing_2017,emile_rotational_2022}. Typically, the optical frequency shift is detected by combining the reflected beam with a reference beam having the matching topological charge $l_\mathrm{ref}=m$, whereupon intensity modulation is observed at the frequency $[l+l_\mathrm{ref}] f_\mathrm{rot}$. In the ''fringe approach'' \cite{anderson_detection_2020}, a detection scheme also used in the present article, two input beams with the topological charges $l$ and $-l$ both strike the rotating object, which can be shown to result in intensity modulation at $2lf_\mathrm{rot}$. The rotational Doppler effect has typically been employed for angular velocimetry of rotating objects and related applications \cite{cheng_rotational_2022,cheng_metrology_2025}. We use it for Fourier-transform absorption spectroscopy.

Fourier-transform (absorption) spectroscopy (FTS) enables the simultaneous detection of the absorption of a sample at multiple different optical frequencies, allowing for the measurement of a wide optical spectrum and the subsequent chemical analysis of the sample in a single measurement \cite{griffiths_fourier_1986}. Conventionally, the technique utilizes a Michelson interferometer, where the optical frequency-dependent linear Doppler frequency shift caused by a reflection from a translating mirror is detected as intensity modulation when the reflected light beam is combined with an unshifted reference beam. Each optical frequency is consequently mapped to intensity modulation at distinct ''down-converted'' frequencies. The recorded time trace (the interferogram) is then Fourier transformed into the corresponding optical spectrum.

In Ref. \citenum{larnimaa_fourier-transform_2024}, we proposed that  similar measurements could be performed by utilizing an optical vortex frequency comb and an interferometer where the translating mirror is replaced by a rotating mirror to exploit the rotational Doppler effect instead of the linear one. If the different optical frequencies are characterized by distinct topological charges $l$, the optical frequencies will be down converted to intensity modulation at distinct modulation frequencies $2lf_\mathrm{rot}$, allowing for the recording of an  interferogram like in conventional FTS. The potential benefits would be fast comb-mode resolved measurements without the need for long mechanical translation arms.

Owing to the scarce availability of suitable light sources, we  performed \cite{larnimaa_fourier-transform_2024} preliminary testing on the feasibility of the proposed rotational-Doppler Fourier-transform spectroscopy (RD-FTS) technique using a tuneable continuous-wave laser and a collection of spiral phase plates to generate vortex modes up to $\sim$10 topological charges. The individual measurements with each of the vortex modes were successfully used to construct an emulated comb measurement of acetylene gas absorption at the 1 \textmu{}m wavelength region. However, the demonstration lacked the crucial element of proving that the proposed technique works when all the different vortex modes, each carried by a different optical frequency, are simultaneously present in the measurement.

In this article, we prove that such multiplexed measurements are indeed possible. By using an acousto-optic modulator (an 80 MHz optical-frequency shifter), a spiral phase plate and a combination of beam samplers and combiners, we generate a three-color optical vortex frequency comb. While spanning only three vortex modes, this simple system allows us to study in detail several new features that the beam multiplexing may have on the measurements. These include the effect of cross talk due to optical misalignment potentially distorting the measured absorption features, topological-charge dependent transmission baselines and increased noise upon beam multiplexing. Despite these issues, we demonstrate successful RD-FTS measurements of an absorption feature of gaseous H${}^{13}$CN at the 1.5 \textmu{}m wavelength region. These results are an important stepping stone for future efforts to scale up the measurements.

In the following, we first explain the experimental setup, the basic principle of the proposed RD-FTS technique and the characterization measurements performed. We then show the  results and discuss the new effects that emerge from beam multiplexing, followed by discussion about the general issues that may limit the future scale up of the measurements. Supplementary material contains detailed discussion about several important features relevant for the RD-FTS technique, such as supporting derivations of the generated intensity modulation signals, instabilities from optical path length fluctuations of the interferometer arms, noise characteristics and further details concerning the cross talk.

\section{Experiment}
\subsection{Setup}
\begin{figure}[ht]
\centering
\includegraphics[width=1\linewidth]{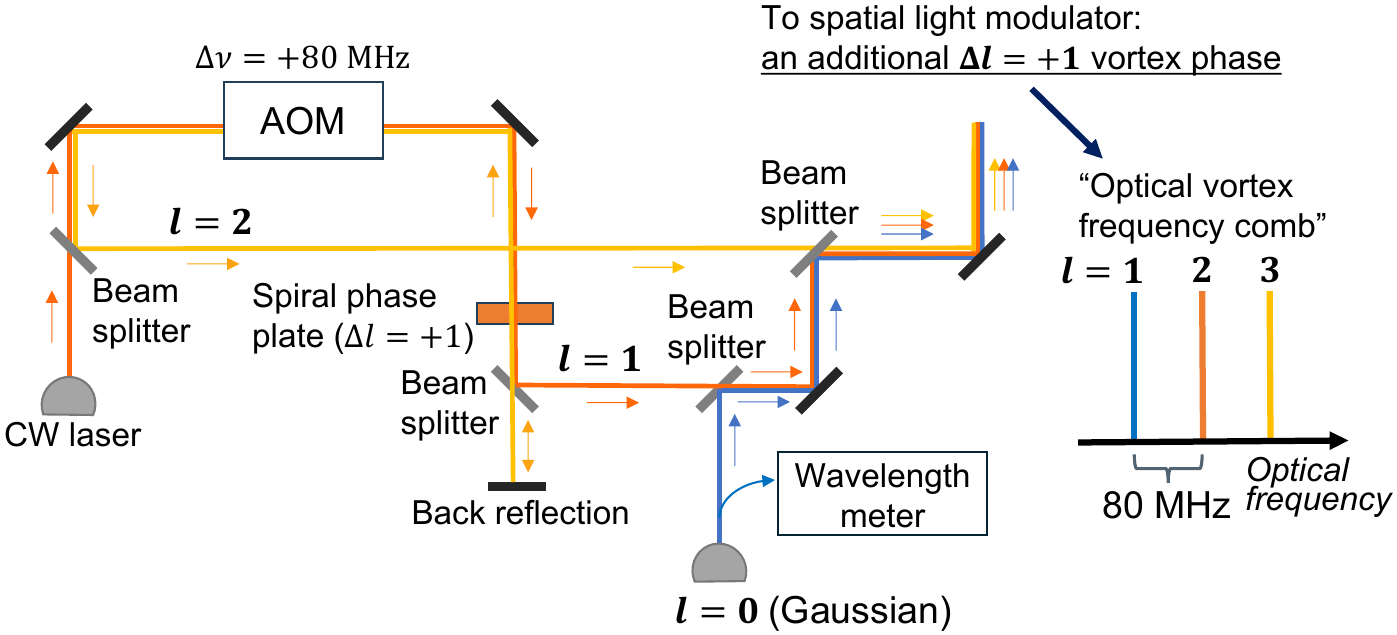}
\caption{Simplified schematic of the optical beam multiplexer. The topological charge $l=0$ beam is derived from the same continuous-wave (CW) laser as the beam that is focused through the acousto-optic modulator (AOM). See supplementary material Section S1 for a detailed version.}
\label{fig1}
\end{figure}

The three-optical-beam multiplexer is presented in Fig. \ref{fig1}. A continuous-wave (CW) laser beam (Toptica CTL 1550) is coupled to free space and focused through an acousto-optic modulator (AOM; Brimrose AMM-80-4-1080), which shifts the optical frequency by 80 MHz. The frequency-shifted beam is recollimated and guided through a spiral-phase plate (SPP; Vortex photonics), resulting in an $l=1$ topological charge beam. Part of this beam is sampled for later recombination. The rest of the beam is back-reflected so that it will again propagate through the SPP and AOM, resulting in a total optical frequency shift of 160 MHz and a topological charge $l=2$. Part of this beam is again sampled (the rest is discarded) and combined with the previously sampled $l=1$ vortex beam, together with a third beam that is a Gaussian ($l=0$) and derived from the same CW laser. A wavelength meter is used to read the wavelength of this Gaussian beam that does not have an optical frequency shift as it bypasses the AOM.

The three combined beams are then guided onto a reflective spatial light modulator  (SLM; HOLOEYE PLUTO-2.1-TELCO-142 LCOS), which increments all the topological charges by one unit. The output is then a three-color optical vortex frequency ''comb'' with 80 MHz optical frequency spacing (160 MHz total optical frequency span) and  the respective topological charges $l=1$, 2 and 3; see the inset in Fig. \ref{fig1}. Beyond the optical vortex frequency comb interpretation, a nice property of this simple system is that any of the three beams can be individually blocked, allowing for measurements with any beam combination. A more detailed description of the three-beam multiplexer and the rest of the experimental setup is given in Section S1 of the supplementary material.

\begin{figure}[ht]
\centering
\includegraphics[width=1\linewidth]{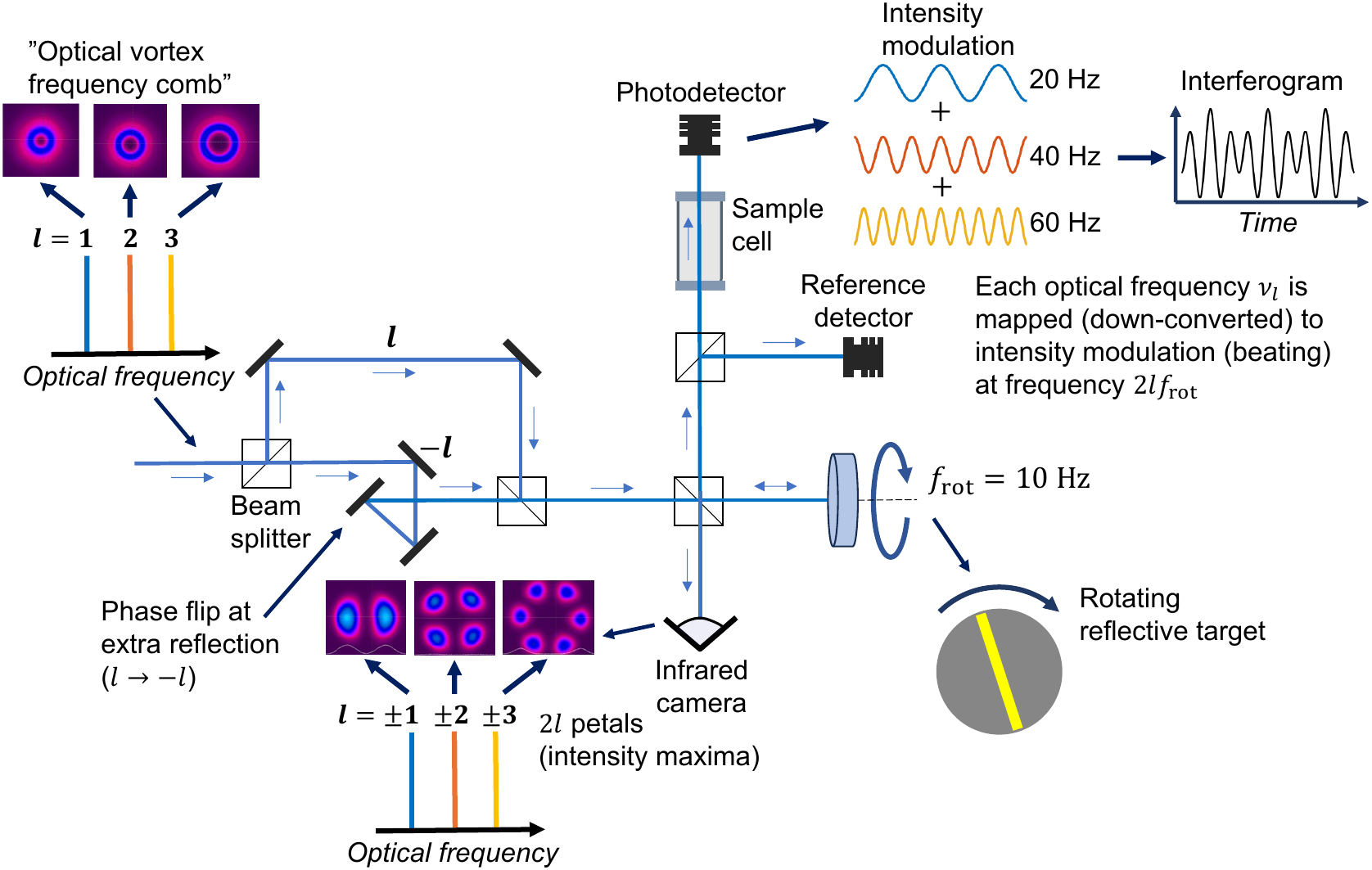}
\caption{Simplified schematic of the rotational-Doppler interferometer. See supplementary material Section S1 for a detailed version.}
\label{fig2}
\end{figure}

The generated three-color vortex beam is  guided into the rotational-Doppler interferometer part of the experimental setup, presented in Fig. \ref{fig2}. The beam is split into the two interferometer arms and combined again. In one of the interferometer arms, an extra reflection flips the topological charges ($l\rightarrow-l$) in that beam. The combined beams strike the rotating mirror with a suitable reflection mask attached. The rotation is carried out by an optical chopper system (Thorlabs MC2000B). The reflection mask is a piece of white paper with a 0.3 mm wide slit taped onto the mirror surface. The reflected beam is separated from the incoming beam and split into the two detection arms. In one of the detection arms, the beam propagates through a gas sample (10 cm long H${}^{13}$CN reference gas cell by Wavelength References at 20 torr pressure) after which it is focused onto a photodetector (Thorlabs PDA20CS-EC; 2 mm active diameter). The other detection arm has no absorbing gas sample because it serves as a reference to calculate the transmission. Note the infrared camera (Ophir SP203P) used to view the spatial intensity interference patterns and to assist in their alignment optimization. 

\subsection{Principle}
When the combined beams from the two interferometer arms are reflected by the rotating mirror, intensity modulation is observed at the photodetector. While the generated intensity modulation signals can be derived rigorously based on the rotational Doppler effect (see Ref. \citenum{larnimaa_fourier-transform_2024}, or supplementary material here), we opt here for a more intuitive explanation.

In the so-called fringe approach \cite{anderson_detection_2020} employed here, the combined beams with the opposite topological charges ($l$ and $-l$) form a spatial intensity interference pattern with $2l$ intensity maxima or ''petals''. It is then quite easy to see that when such a petal pattern strikes the rotating mirror with the rotation frequency $f_\mathrm{rot}$ and with a suitable reflectivity mask attached, intensity modulation is generated at the frequency $2lf_\mathrm{rot}$ as the rotating target sweeps over the $2l$ intensity maxima in one revolution. It is noteworthy that the specific shape of the rotating target affects the amplitudes of the generated intensity modulation signals, typically in a topological-charge dependent manner. The choice for the specific shape of the rotating target used here is justified in supplementary material Section S1. 

We use a rotational frequency $f_\mathrm{rot}=10$ Hz. This means that ''Beam 1'' with the topological charge $l=1$ (and the optical frequency $\nu_{l=1}\equiv\nu)$ would result in intensity modulation at 20 Hz. Similarly, ''Beam 2'' ($l=2$; $\nu_{l=2}=\nu+\Delta\nu$, with $\Delta\nu=80$ MHz) and ''Beam 3'' ($l=3$; $\nu_{l=3}=\nu+2\Delta\nu$) would result in intensity modulation at 40 Hz and 60 Hz, respectively.

However, any optical misalignment or  spatial distortion of the optical beams will result in the emergence of impurity signals. For example, even though Beam 1 should ideally result in intensity modulation only at 20 Hz (''main signal''), due to misalignment, some intensity will be found at modulation frequencies, say, 40 Hz and 60 Hz (''impurity signals''). 

When the three beams are simultaneously present in the measurement, the interferogram observed on the photodetector is the direct sum of these individual ''single-beam interferograms''. However, the impurity signals present in each single beam interferogram will result in cross talk, leading to distortion of the measured absorption feature and other effects that we discuss at length in this article.

\begin{figure}[]
\centering
\includegraphics[width=1\linewidth]{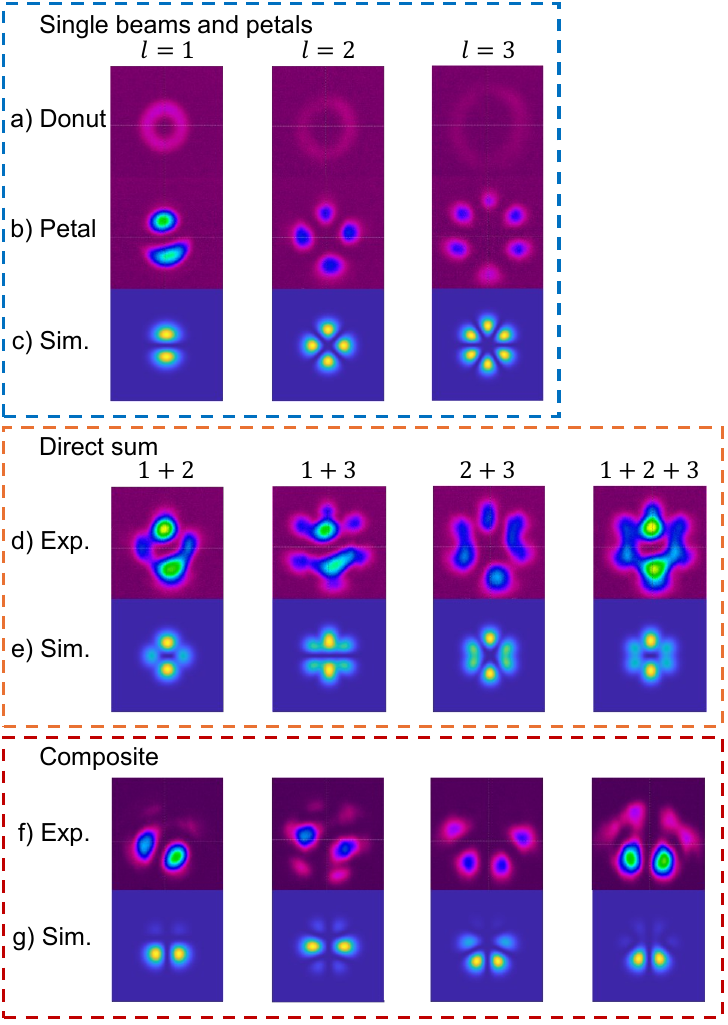}
\caption{Experimental (panels a, b, d and f; measured with the infrared camera in Fig. \ref{fig2}) and simulated (panels c, e and g) spatial intensity interference patterns. Panel a) shows the vortex beam donut intensity distributions when one of the interferometer arms is blocked and when only a single beam is present at a time. Clear ellipticity is observed, which is due to the acousto-optic modulator (explained in Section \ref{sec3:1}). Panel b) shows the corresponding petal patterns. Some evidence of misalignment can be seen: the patterns are  asymmetric, best observed when compared to the corresponding simulations in panel c). Panel d) shows the overall intensity distributions observed with different combinations of the three vortex beams; panel e) is the corresponding simulation, which is the result from summing up the corresponding petal patterns from panel c). Panel f) shows the overall intensity distributions with different beam combinations when the acousto-optic modulator is bypassed and thus the beams have the same optical frequency; panel g) is the corresponding simulation.}
\label{fig3}
\end{figure}

Similarly, when multiple optical beams are simultaneously present in the measurement, the overall spatial intensity distribution observed on the infrared camera is the direct sum of the individual petal patterns, as shown in Fig. \ref{fig3}. The situation is strikingly different if the beams are multiplexed with the acousto-optic modulator bypassed, in which case the beams have the same optical frequency and new composite petal patterns  emerge due to mixing between the individual topological charges. While this case with the AOM bypassed is not directly relevant to the proposed RD-FTS technique, the measurement nicely illustrates the difference compared to the relevant case where the topological charges are carried by distinct optical frequencies.

To be more precise, even if the topological charges are carried by distinct optical frequencies, mixing between the different topological charges emerge. However, the resulting additional petal patterns have the number of intensity lobes $|l_i\pm l_j |$ with $i,j\in\{1,2,3\}\wedge(i\neq j)$ and they rotate with speeds proportional to the different multiples of the optical frequency difference $\Delta\nu=80$ MHz (see supplementary material Section S2 for an explicit derivation). Neither the infrared camera nor the photodetector used is fast enough to observe such rotating petal patterns or the corresponding intensity modulation signals. The additional intensity modulation signals could nevertheless be easily filtered out if a sufficiently fast photodetector were used. Such filtering is routinely employed in other Fourier-transform spectroscopy schemes \cite{coddington_dual-comb_2016}. Throughout the present text, therefore, we continue to describe the interferogram to form as the direct sum of the single beam interferograms, whose frequencies lie close to DC (in our case, below 100 Hz), ignoring the fast signals around the optical frequency difference $\Delta\nu$ (80 MHz). However, for completeness and to confirm the present theory, in supplementary material Section S3, we modify the experimental setup to observe also those signals.

\subsection{Measurement procedure}
\subsubsection{Sample}
We target the P(22e) absorption line in the $2\nu_1$ C-H stretching rovibrational band of pure gaseous H${}^{13}$CN (20 torr pressure, 10 cm absorption path length) at 1559.82 nm (6411.0 cm$^{-1}$) \cite{gordon_hitran2024_2026}. In these conditions, the observed absorption peak transmission is 87.5 \%  and the observed half-width-at-half-maximum (HWHM) is 0.0131 cm$^{-1}$ ($\sim$400 MHz). This absorption line  was strong enough to ensure high enough sensitivity but also to offer narrow enough linewidth to match nicely the 80 MHz optical vortex comb frequency spacing, corresponding to $\sim$5 points per HWHM.

\subsubsection{Single beam measurements}
\begin{figure}[ht]
\centering
\includegraphics[width=1\linewidth]{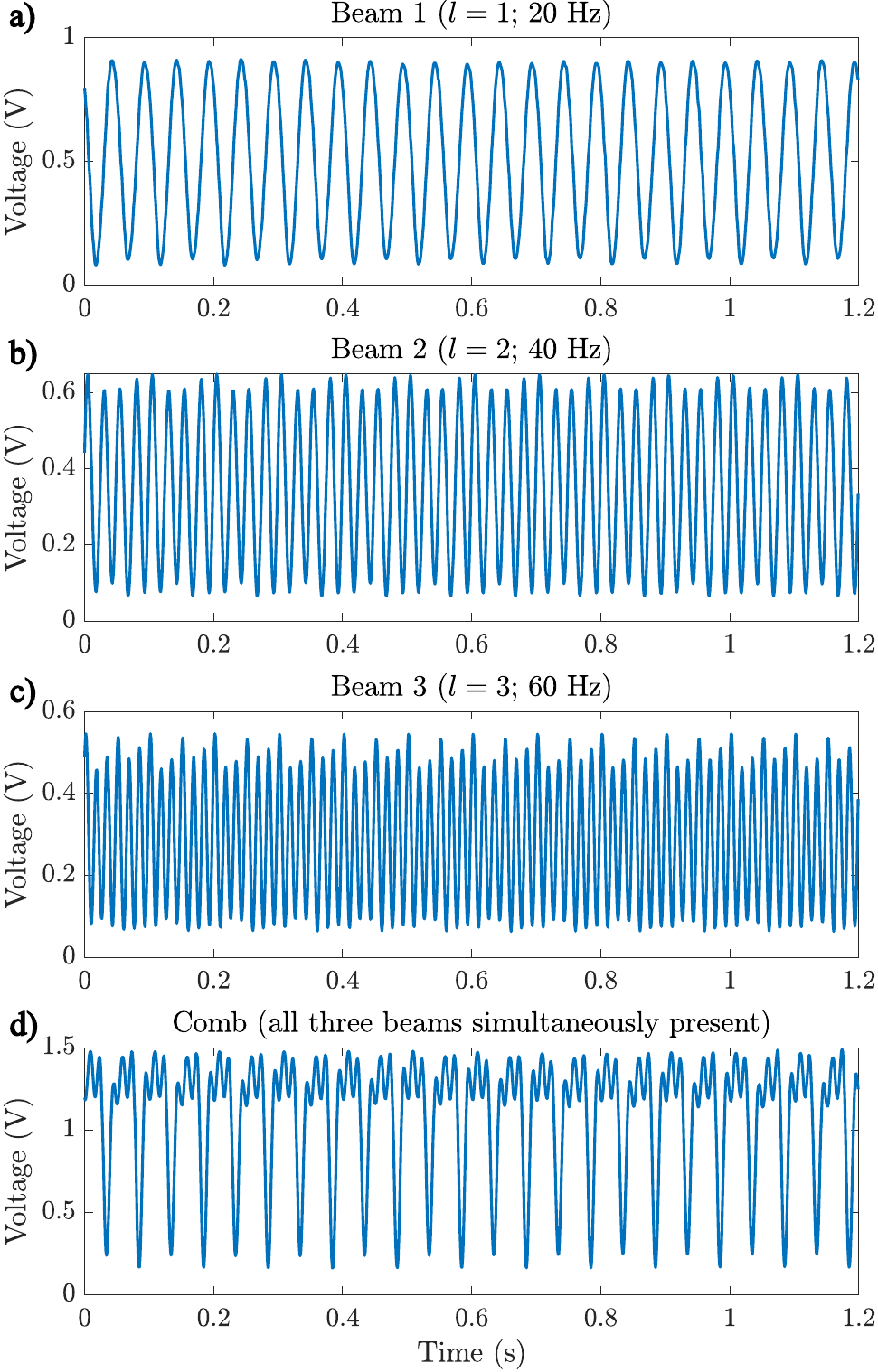}
\caption{Typical single beam interferograms (panels a-c) and the comb interferogram (panel d; i.e., the interferogram when all three optical beams are simultaneously present in the measurement). Observing the single beam interferograms, they appear like almost-pure sinusoids; the signal impurities are due to spatial distortions and optical misalignment of the beams. Qualitatively, the comb interferogram appears like the direct sum of the individual interferograms, as expected. The corresponding modulation spectra (the Fourier-transforms after cosine bell apodization) are shown in Fig. \ref{fig5}.}
\label{fig4}
\end{figure}

We first measured the HCN absorption line separately with each of the three beams (by blocking the two other beams in Fig. \ref{fig1}). For each of these ''single-beam measurements'', the laser frequency was scanned stepwise over $\sim$6 GHz (or $\sim$0.2 cm$^{-1}$; 73 points per spectrum; $\sim$80 MHz point spacing). At each step, a 1.2 s long interferogram was recorded (Fig. \ref{fig4}). It was Fourier transformed to yield the corresponding ''modulation spectrum'' (Fig. \ref{fig5}). The main modulation peak height was picked, and the process was repeated for the interferogram measured with the reference detector. These two modulation peak height values were ratioed to yield the transmission for that laser wavelength. The laser wavelength was then stepped, and the process was repeated until the whole absorption feature was measured.

The above-described measurements yield three transmission spectra (Fig. \ref{fig6} panel a), each measured with a different topological charge beam and without the presence of the other two beams. We may compare these three measurements to see if there are any differences between them. Ideally, the measured HCN transmission peaks should be identical, apart from an expected optical frequency shift: The wavelength is measured for the beam that bypasses the AOM. Therefore, if the transmissions are plotted as a function of this wavelength reading, the transmission peak measured with Beam 2 by tracking the 40 Hz modulation peak (Beam 3; 60 Hz) should be shifted by 80 MHz (160 MHz) compared to that measured with Beam 1 (modulation peak at 20 Hz). These measurements also serve as a reference for the measurements performed with all three optical beams simultaneously present (discussed below) to scope the effects that the beam multiplexing can have on the transmission spectra. 

\subsubsection{Comb measurements}\label{sec2:3:3}
We then repeated the above-like measurements, but this time all three beams were simultaneously present. The process was otherwise the same, but for each modulation spectrum, we would pick all three main modulation peaks (at 20 Hz, 40 Hz and 60 Hz). In other words, for each interferogram measurement, we obtain three transmission values, each ideally describing absorption at different optical frequencies (separated by 80 MHz set by the AOM). Therefore, in principle three times less wavelength tuning steps would be required to record the transmission spectrum with the same spectral point spacing as in the single beam measurements. However, we still tuned here the seed laser in steps of 80 MHz so that the measurements can be analyzed in two different ways:
\begin{itemize}
    \item[1)] We may track the height of a chosen modulation peak as a function of the laser wavelength, ignoring the other modulation peaks. The resulting transmission spectrum can then be directly compared with the corresponding single beam measurement to reveal any effects that  the presence of the other two optical beams has on the spectrum.
    \item[2)] We may track simultaneously all three main modulation peak heights but consider only every second seed laser wavelength scan step. In effect, the wavelength scanning corresponds to tuning the center frequency of the three-color optical vortex frequency comb over the absorption line.
\end{itemize}	

While the measurement interpretation 2) yields the main results of the present article, in the following, we first study the results from interpretation 1) to illustrate several interesting features arising from the beam multiplexing.

\section{Results}\label{sec3}
\subsection{Modulation spectra}\label{sec3:1}
\begin{figure}[ht]
\centering
\includegraphics[width=1\linewidth]{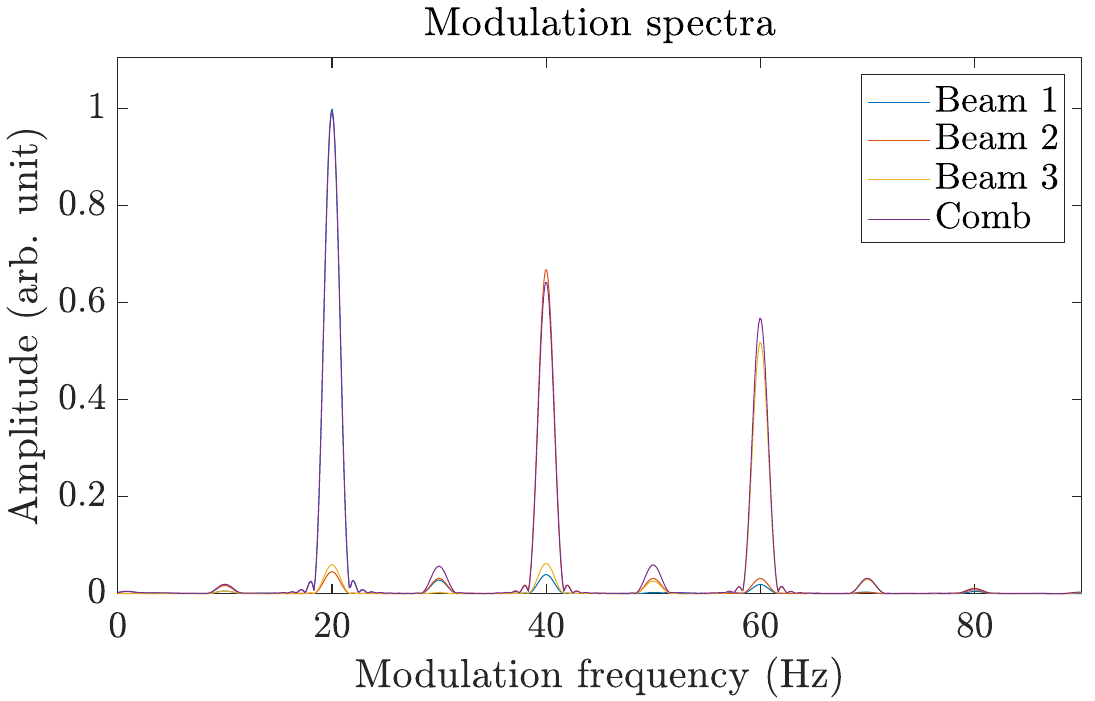}
\caption{The absolute-valued Fourier transforms of the interferograms in Fig. \ref{fig4}. The peak heights at the modulation frequencies 20 Hz, 40 Hz and 60 Hz in the comb measurement  almost match those from the single beam measurements. The discrepancies result from impurity peaks in the single-beam spectra, which can either add to or subtract from the main peak at a given modulation frequency upon beam multiplexing, as explained in the text.}
\label{fig5}
\end{figure}

Fig. \ref{fig5} shows the modulation spectra corresponding to the interferograms. For the single beams, the presence of impurity peaks is obvious. For example, for Beam 1, the highest impurity peak (at 40 Hz) is 4 \% of the corresponding main peak (at 20 Hz). Similarly, for Beam 2 (Beam 3), the highest impurity peak is 7 \% (12 \%) of the main peak at 40 Hz (60 Hz). Assuming all the impurity peaks would sum up in phase with the respective main peaks, the cumulative cross talk (overall impurity signal compared to the ideally pure signal) is 11 \%, 15 \% and 10 \%, for the peaks at 20 Hz, 40 Hz and 60 Hz, respectively. Currently, the cross talk is limited by the ellipticity of the optical beam caused by the acousto-optic modulator (AOM)\cite{eddie_h_young_design_1981} despite experimental optimization of the optical beam focusing to match the acoustic mode of the AOM (see supplementary material Section S1). By using a single Gaussian beam that bypasses the AOM, and by using the SLM to test different topological charges, the best cross talks we have achieved so far  with careful alignment are below 2 \% for the topological charges 1 and 2, and below 6 \% for the topological charge 3. The corresponding cumulative cross talks were 4 \%, 7 \% and 2 \%, respectively. The cumulative cross talk is expected to increase upon multiplexing ever more optical beams.

Note that we use equal optical powers for all three beams, typically 150 \textmu{}W per beam at the rotational-Doppler interferometer entrance. The resulting intensity modulation amplitudes of the main signals for Beams 2 and 3 (at 40 Hz and 60 Hz) are 67 \% and 52 \%, respectively, compared to the amplitude of the main signal for Beam 1 (at 20 Hz). This is expected, because  the modulation amplitudes typically decline as a function of the topological charge for a given rotating target \cite{anderson_detection_2020,larnimaa_advanced_2025}. 

Ideally, the modulation peak heights at 20 Hz, 40 Hz and 60 Hz in the comb measurement in Fig. \ref{fig5} should match those from the single beam measurements. However, due to the cross talk, this is not exactly the case. Generally, there is an unknown phase relation between the different main and impurity signals. Even if the main signals would sum up in phase to form the comb interferogram, the different impurity signals present in the single beam interferograms are not necessarily expected to sum up in phase with the corresponding main signals. This is exemplified in supplementary material Section S8.

In the case of Fig. \ref{fig5}, we observe that the impurity signals at 20 Hz (from Beams 2 and 3) approximately cancel each other, leaving the main signal at 20 Hz almost unaffected. Similarly, for the signal at 40 Hz (at 60 Hz), the net effect of the impurity signals is to slightly decrease (increase) the overall signal compared to the corresponding single beam case.

If the direct sum hypothesis holds, one should in principle be able to reproduce the experimental comb interferogram (Fig. \ref{fig4} panel d) by summing up the individual single beam interferograms (Fig. \ref{fig4} panels a-c). In supplementary material Section S7, we show that this is indeed possible.

\subsection{Transmission spectra with individual beams}
Fig. \ref{fig6} panel a) shows the three transmission spectra measured with the three single beams, while panel b) shows the corresponding measurements when all three optical beams were simultaneously present in the measurement (the comb measurement interpretation 1 defined in Section \ref{sec2:3:3}).
\subsubsection{Single beams}
\begin{figure*}[ht]
\centering
\includegraphics[width=1\linewidth]{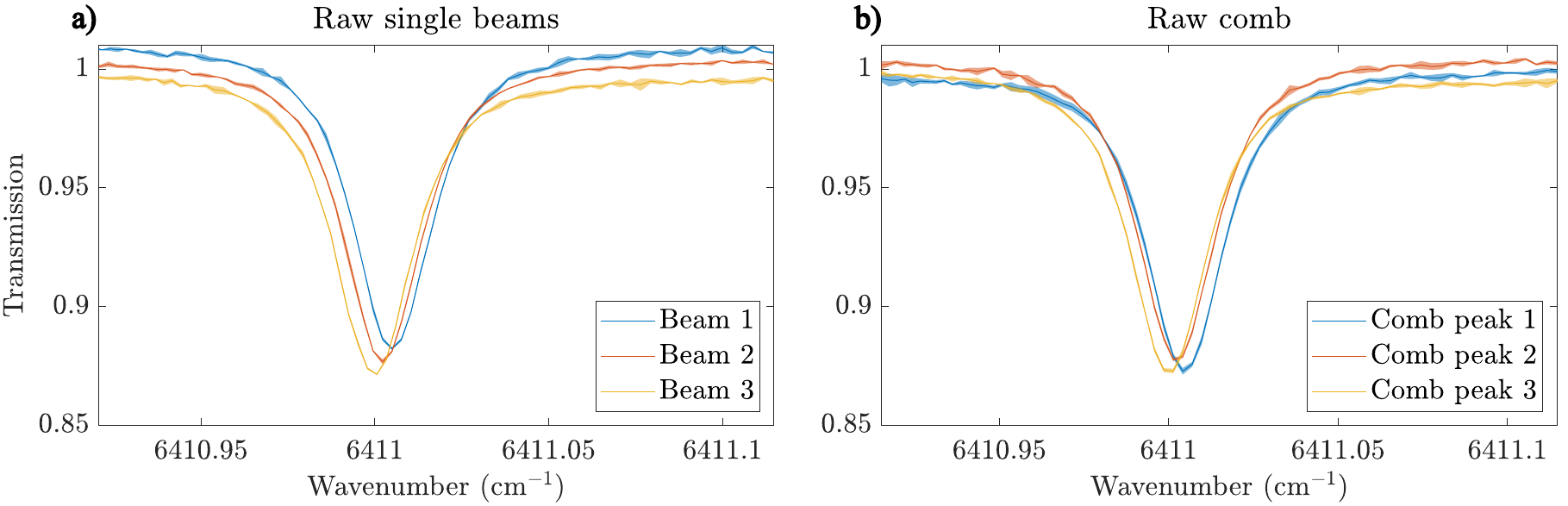}
\caption{Measured transmission spectra of the HCN absorption feature with the single beams (panel a), and with all three optical beams simultaneously present (panel b). The shaded areas describe the standard deviation of three subsequent spectral measurements. The noise is slightly increased, and the transmission baseline levels are slightly changed due to the beam multiplexing in b) compared to a). For both panels, the HCN absorption peaks are shifted in optical frequency depending on the beam used, because all traces use the wavelength reading that corresponds to Beam 1, which bypasses the AOM.}
\label{fig6}
\end{figure*}

First, panel a) of Fig. \ref{fig6} shows the expected result that the HCN transmission peaks measured with the different  beams are shifted in frequency relative to each other because the wavelength axes here correspond to that measured for Beam 1, which bypasses the AOM. Voigt-profile fits to these transmission spectra revealed that the optical frequency shift for the spectrum measured with Beam 2 (Beam 3) is  the expected 80 MHz (160 MHz). The fits are shown in supplementary material Section S4.

The second, initially unexpected feature between the measurements in panel a) of Fig. \ref{fig6} is that the transmission baselines differ between the different topological charge beams. This has been a persisted feature in our measurements. The effect was observed even when one of the interferometer arms was blocked, the rotating target was removed and when a Gaussian beam was used but its size was  varied with the SLM, suggesting that the effect originates from  spatial nonuniformities in the detector or other optical components.

Despite the changing baseline levels between the three transmission spectra in panel a) of Fig. \ref{fig6}, individual Voigt fits showed that the retrieved absorption line widths and line areas were basically identical between the measurements (see supplementary material Section S4).

\subsubsection{Multiple beams}
Comparing the measurements in panel b) of Fig. \ref{fig6} to those in panel a), the beam multiplexing appears to have the following effects on the measurements: 1) the baseline levels are again changed and 2) the overall noise is slightly increased. However, the transmission peak shifts and the retrieved absorption lineshape parameters are basically unaffected (see supplementary material Section S4).

Regarding point 1), the effect of the changing transmission baselines can be explained within the direct sum hypothesis: if the effective power split ratios between the detection arms are unequal for the different topological charge beams due to spatial nonuniformities at the detectors or optical components, the transmission baselines in the multiplexed beam case are changed in the presence of cross talk, as derived in supplementary material Section S6.

Similarly, regarding point 2), the  increased transmission noise upon beam multiplexing is also  due to the presence of cross talk: the different impurity signals transfer noise between the different detection channels, which the normalization (calculating the transmission) by the reference detector is unable to perfectly eliminate. This too is shown in  supplementary material Section S6, where we also further characterize the observed transmission noise increase.

\subsection{Transmission spectra from comb measurements}\label{sec3:3}
Here we compare the transmission spectra measured with the three-color optical vortex comb (comb measurement interpretation 2 defined in Section \ref{sec2:3:3}) against a reference measurement, which we take to be the single beam measurement performed with Beam 1 (the blue trace in Fig. \ref{fig6} a). Due to the different transmission baseline levels between the different topological charge beams discussed in the preceding section, an additional baseline normalization step is required for the comb measurement. This data processing step is explained in supplementary material Section S5.

Fig. \ref{fig7} shows three different transmission spectra: a Voigt profile fit to the reference measurement, an ''emulated comb'' measurement, and the true comb measurement. The lattermost measurement is the main interest of the current discussion, while the emulated comb measurement is constructed from the single beam measurements similarly to what was done in Ref. \citenum{larnimaa_fourier-transform_2024}: it artificially circumvents the potential distorting effects of the cross talk.

We can see from Fig. \ref{fig7} that the points in the true comb measurement nicely follow the shape of the true underlying absorption feature. In other words, the different topological charge beams in the optical vortex frequency comb indeed sample different parts of the absorption feature, which is the desired outcome.

Fig. \ref{fig8} shows the corresponding Voigt profile fit residuals. A fourth residual is also plotted. It is from a simulation that considers the effect of the cross talk \cite{larnimaa_advanced_2025}. It assumes the experimental impurity signal amplitudes but such that all the main and impurity  signals sum up in phase, thus illustrating the worst-case distortion by the cross talk.

We can conclude from Fig. \ref{fig8} that the reference measurement residuals do not exhibit any systematic features and that the overall noise level is the smallest for this measurement (the values are collected in Table \ref{tab1}). The emulated comb measurement performs almost as well as the reference one but the overall noise level is slightly poorer (it is limited by the noisiest topological charge beam present). The overall noise level in the true comb measurement is  similar to the emulated case. However, obvious systematic oscillation of the residuals is observed under the absorption feature. This is the distorting effect of the cross talk, proved by the simulated comb measurement which exhibits the same kind of oscillation. Interestingly, the retrieved absorption lineshape parameters (the line center, the linewidth and line area) do not exhibit any considerable differences between the different measurements (see supplementary material Section S4).
\begin{figure}[ht]
\centering
\includegraphics[width=1\linewidth]{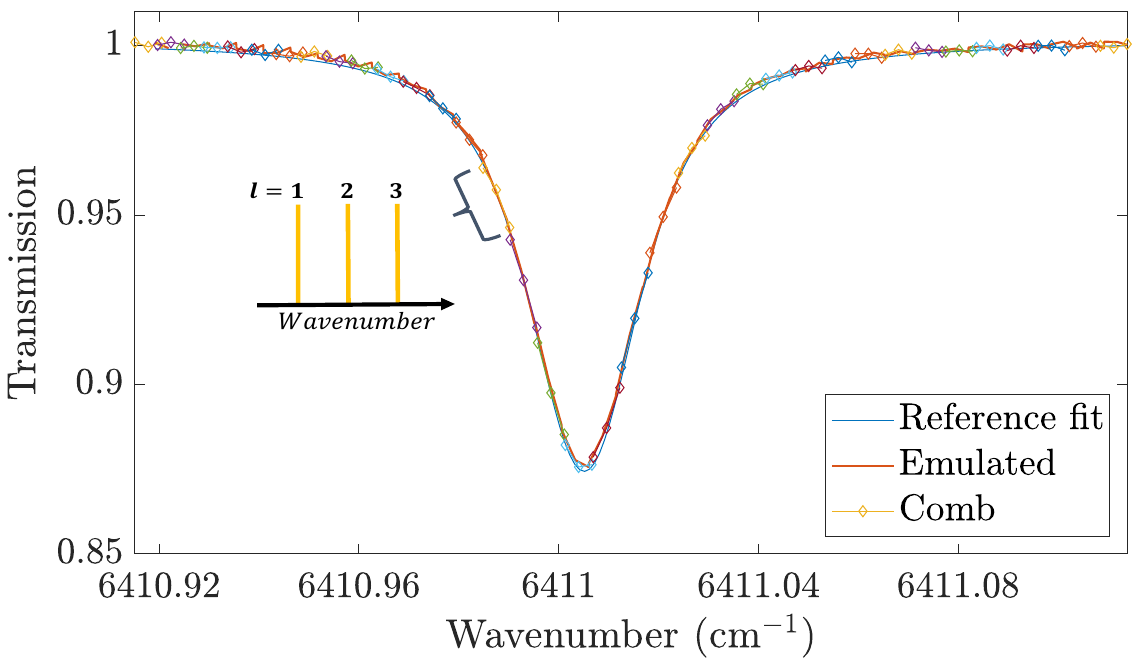}
\caption{Transmission spectrum of the HCN absorption feature measured with the three-color optical vortex frequency comb (the diamond markers). The reference trace is a Voigt profile fit to the single beam measurement with Beam 1 in Fig. \ref{fig6} a). The emulated trace is a comb measurement constructed from the single beam measurements (from the traces in Fig. \ref{fig6} a). It artificially eliminates the potential absorption feature distortion due to cross talk. Corresponding fit residuals are shown in Fig. \ref{fig8}.}
\label{fig7}
\end{figure}
\begin{figure}[ht]
\centering
\includegraphics[width=1\linewidth]{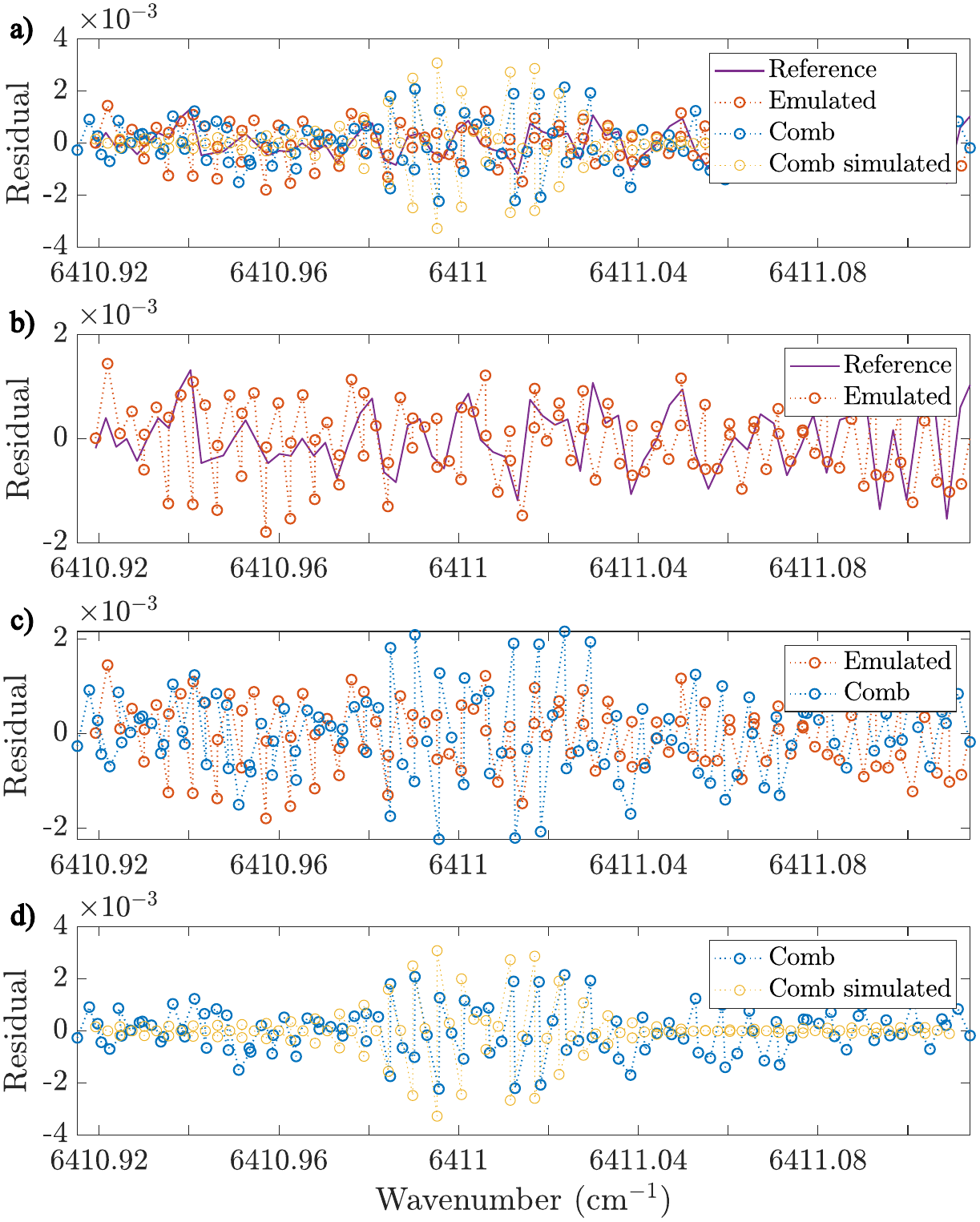}
\caption{Voigt profile fit residuals corresponding to the comb measurement in Fig. \ref{fig7} (blue circles). The different panels are otherwise identical, but only selected residual traces are plotted together. Included are fit residuals from the reference measurement (the single beam measurement with Beam 1 in Fig. \ref{fig6} a), an emulated measurement constructed from the single beam measurements in Fig. \ref{fig6} a (it artificially eliminates the potential absorption feature distortion due to cross talk), and a simulated comb case (which considers also the cross talk but without the presence of measurement noise).  The standard deviations of the residuals are collected in Table \ref{tab1}.}
\label{fig8}
\end{figure}
\begin{table}[ht]
\caption{The standard deviations of the fit residuals in Fig. \ref{fig8}, the maximum minus minimum residual values relative to the transmission peak depth (0.1253), and the signal-to-noise ratios, defined as the transmission peak depth divided by the standard deviation of the fit residuals. The total measurement time per spectral point excluding potential dead time is 3.6 s (1.2 s long interferograms with three spectra averaged).}\label{tab1}
\begin{tabular}{lccc}
\toprule Case & Std ($10^{-4}$) & Max--min (\%) & SNR \\
\midrule Reference & 6.2 & 2.3 & 202 \\
Emulated & 7.3 & 2.6 & 169 \\
True comb & 9.0 & 3.5 & 139 \\
Comb simulation & 9.4 & 5.1 & 132 \\ \bottomrule
\end{tabular}
\end{table}
\section{Discussion and conclusion}
We have so far proved that the new rotational-Doppler Fourier-transform spectroscopy (RD-FTS) technique proposed in Ref. \citenum{larnimaa_fourier-transform_2024}  works even when multiple optical beams characterized by distinct topological charges and optical frequencies are simultaneously present in the measurement, a crucial demonstration unfortunately missing from the work in Ref. \citenum{larnimaa_fourier-transform_2024}. Indeed, ideally the multiplexed optical beams behave independently, resulting in an interferogram similar to other Fourier-transform spectroscopy schemes and thus allowing for the simultaneous detection of absorption at multiple different optical frequencies.

In practice, however, the RD-FTS technique may be  less robust than other Fourier-transform spectroscopy schemes, because the down-conversion here depends on the spatial intensity distributions of the optical beams remaining pristine and any optical misalignment can result in impure down-conversion difficult to eliminate completely. For example, in the current demonstration, the cumulative cross talk is in the 10–15 \% range, limited by the beam ellipticity caused by the acousto-optic modulator (AOM). Complementary testing by bypassing the AOM showed promise to improve the cumulative cross talk to below 5 \%  with careful alignment. However, the cumulative cross talk is expected to increase when introducing more beams to the experiment.

The cross talk will distort the measured transmission spectra, which was evident in the measurements when studying the residuals from Voigt profile fits. However, no obvious differences between the retrieved lineshape parameters were observed, even in the case of fitting to a simulated transmission feature that includes the effect of the cross talk but that does not suffer from   measurement noise.

Regarding sensitivity, the standard deviations of the fit residuals were typically below 10$^{-3}$ in transmission units, which we believe is a competent result \cite{hodgkinson_optical_2013}; the modest SNR of 100–200 is due to the relatively weak HCN absorption peak targeted. Complementary analyses in supplementary material Section S6 study the ideal case where potential systematic effects from wavelength scanning and from using an insufficiently accurate lineshape fit model are disregarded. They show promise to reach transmission noise levels below $10^{-4}$ with averaging. 

However, it was observed that beam multiplexing increases  noise at each detection channel due to cross talk, a trend expected to continue upon multiplexing even more optical beams. One important source of instability discussed further in supplementary material Section S6 is optical path length fluctuations between the interferometer arms, which can modify the phase relationships between the different intensity modulation signals, affecting the effective amount of cross talk and further increasing the transmission noise. Constructing the interferometer inside a cover helped to reduce these fluctuations.

In addition to the potential instabilities due to the interferometer, also the following feature of the current RD-FTS implementation may limit its sensitivity compared to other more conventional approaches: the reflectivity mask attached onto the rotating mirror typically blocks most of the input optical power, and the resulting intensity modulation depth introduced onto the remaining optical power is typically much less than 100 \%. In supplementary material Section S6, we study the importance of this effect by blocking one of the interferometer arms, removing the target and using an external optical chopper as the intensity modulator. We found that the increase in the modulation depth and/or optical power reaching the photodetectors led to sensitivity gains, reaching the $5\times10^{-5}$ noise level with averaging.

All in all, the biggest future challenge for the proposed RD-FTS technique is to manage the scale up – the ultimate future goal of the proposed RD-FTS technique would be to have many more optical beams such that the targeted absorption feature  could be measured in a single measurement without the need for any wavelength scanning. Based on the pioneering work in Ref. \citenum{larnimaa_fourier-transform_2024}, the simultaneous use of vortex beams up to the topological charge $\sim$10 should be plausible, provided that a suitable light source for this purpose could be developed. However, taking into consideration the above points on the expectedly increasing cross talk, noise from beam multiplexing and the decrease in the modulation depths, combined with the knowledge that the beam divergences and thus beam sizes typically increase with the topological charge \cite{padgett_divergence_2015}, reaching multiplexed vortex beams up to 100 or more topological charges sounds unfeasible with the current implementation. On the other hand, vortex beams with the topological charge of a few 10s have been successfully used in rotational-Doppler effect experiments \cite{zhu_rotating_2023,zhai_detection_2019,zhai_remote_2020,qiu_detection_2022}. More generally, topological charges in the few-thousand range have been successfully generated \cite{shen_generation_2013,fickler_quantum_2016}.

Even with 10 modes, it would  be possible to cover  a $\sim$100 nm wide optical bandwidth at the telecom 1.5 \textmu{}m wavelength region with currently available optical vortex frequency combs, albeit with optical frequency spacings in the few-100 GHz range \cite{li_coherent_2024,liu_integrated_2024,chen_integrated_2024}. Unfortunately, unless managing to perform interleaved measurements \cite{yu_gas-phase_2018}, such large frequency spacings are unsuitable for gas absorption spectroscopy, where the absorption linewidths are below 10 GHz.

While the proposed RD-FTS technique offers an intriguing new application for optical vortex beams and the rotational Doppler effect, the technique in its current state cannot compete with conventional FTS \cite{griffiths_fourier_1986} or the current gold standard of dual-comb spectroscopy (DCS) \cite{coddington_dual-comb_2016}. Optimistically, however, the technique does offer potential benefits compared to these techniques, as outlined in Ref. \citenum{larnimaa_fourier-transform_2024}: while only a single light source is required (cf. DCS), fast mode-resolved measurements can be performed with a compact experimental setup without the need for long mechanical scanning arms (cf. conventional FTS). For example, the 10 Hz rotational frequency scanning used here results in mode-resolved measurements after an interferogram recording time of only $>50$ ms ($=1/2f_\mathrm{rot}$), corresponding to the optical frequency resolution of 80 MHz used here. Such resolution would typically require mechanical scanning well exceeding 1 m in conventional FTS, or alternatively excessive interleaved measurements \cite{sterczewski_subnominal_2024}. The rotational frequency in our current setup is limited to few tens of Hz due to the bulky mirror mount attached to the optical chopper system. With better engineering, much faster scanning could be achieved as rotating scanners can routinely reach kHz rotational speeds \cite{hashimoto_phase-controlled_2018}.



%
%

%

\section*{Supplementary Material}
See supplementary material for further details on the experimental setup, signal derivations, supporting characterization measurements and data analysis, noise characteristics, and further discussion on the cross talk.

\begin{acknowledgments}
We thank Dr. Juho Karhu for fruitful discussions on the project and feedback on the manuscript. This work was supported by the Research Council of Finland through the project Integrated optical vortex comb (decision no. 360952). Open access funded by Helsinki University Library.
\end{acknowledgments}

\section*{Author Declarations}
\subsection*{Conflict of Interest}
The authors have no conflicts to disclose.
\subsection*{Author Contributions}
\textbf{Santeri Larnimaa:} Conceptualization (equal); Formal analysis (lead); Investigation (lead);  Visualization (lead); Writing -- original draft (lead); Writing -- review and editing (equal).
 \textbf{Markku Vainio:} Conceptualization (equal); Supervision (lead); Writing -- review and editing (equal).
\section*{Data Availability}
The data that support the findings of this study are available from the corresponding author upon reasonable request.

\bibliography{references}
\pagebreak
\foreach \p in {1,...,30} {
    \clearpage
    \thispagestyle{empty} 
    \begin{figure}[p]
        \centering
        \includegraphics[width=\textwidth, height=\textheight, keepaspectratio, page=\p]{RD_FTS_supplement_Larnimaa_2026_V7_final.pdf}
    \end{figure}
    \clearpage
}
\end{document}